%% file: main.tex
\documentclass[10pt, conference, letterpaper]{IEEEtran}
\IEEEoverridecommandlockouts
\usepackage{amsmath,amsfonts}
\usepackage{algorithmic}
\usepackage{array}
\usepackage{times}  
\usepackage{newtxtext,newtxmath}  
\usepackage{makecell}
\usepackage{textcomp}
\usepackage{stfloats}
\usepackage{url}
\usepackage{verbatim}
\usepackage{graphicx}
\usepackage{cite}
\usepackage{lipsum}
\usepackage{caption}
\usepackage{subcaption}
\usepackage[normalem]{ulem}

\usepackage{amsmath,amssymb,amsfonts,multirow}
\usepackage{extarrows}
\usepackage[ruled,linesnumbered,vlined]{algorithm2e}
\usepackage{tikz}
\usepackage{tabularx}
\usepackage{cleveref,enumitem}

\crefname{definition}{Definition}{Definitions}
\crefname{proposition}{Proposition}{Propositions}
\crefname{theorem}{Theorem}{Theorems}
\crefname{lemma}{Lemma}{Lemmas}
\crefname{corollary}{Corollary}{Corollaries}

\crefname{equation}{Eq.}{Eqs.}
\crefname{figure}{Fig.}{Figs.}
\crefname{subfigure}{Fig.}{Figs.}
\crefname{algorithm}{Alg.}{Algs.}

\crefname{table}{Table}{Tables}
\crefname{section}{Section}{Sections}
\crefname{example}{Example}{Examples}
\crefname{line}{Line}{Lines}

\usepackage{graphicx}
\usepackage[caption=false,font=footnotesize]{subfig}
\usepackage{textcomp}
\usepackage{xcolor}
\usepackage{booktabs}
\usepackage{colortbl}
\newtheorem{lemma}{Lemma}

\newcounter{example}

\newenvironment{proof}{{\it Proof:}}{\hfill $\square$\par}
\newtheorem{definition}{Definition}

\newcommand{\etal}{\textit{et al. }}
 
\newcommand{\forget}[1]{}  

\newcommand\Link{[v_a,v_b]}
\newcommand\ATS{e^{\Link}}
\newcommand\flowset{\mathcal{F}}
\newcommand\flowsetonlink{\mathcal{F}^{\Link}}
\newcommand\flowsetonlinkwithpriority[1]{\mathcal{F}^{\Link}_{#1}}
\newcommand\prioritylevel{P^{\Link}}
\newcommand\bandwidth[1]{C^{#1}}
\newcommand\flow[1]{f_{#1}}
\newcommand\route[1]{R_{#1}}
\newcommand\burst[1]{b_{#1}}
\newcommand\rate[1]{r_{#1}}
\newcommand\packet[1]{l_{#1}}
\newcommand\transmissiondelay[1]{t_{#1}^{\Link}}
\newcommand\priority[1]{p_{#1}^{\Link}}
\newcommand\ddl[1]{D_{#1}}
\newcommand\localddl[1]{D_{#1}^{\Link}}
\newcommand\wcqdf[2]{w_{#1,#2}^{\Link}}

\newcommand\delaybound[1]{T_{#1}^{\Link}}
\newcommand\EtEdelaybound[1]{T_{#1}}

\newcolumntype{Y}{>{\centering\arraybackslash}X}

\def\BibTeX{{\rm B\kern-.05em{\sc i\kern-.025em b}\kern-.08em
    T\kern-.1667em\lower.7ex\hbox{E}\kern-.125emX}}

\usepackage{eso-pic}
\AtBeginDocument{%
  \AddToShipoutPictureFG{%
    \AtPageUpperLeft{%
      \put(0.65in,-0.35in){%
        \normalfont\small
        Preprint. Accepted for publication at the
        2027 IEEE International Conference on
        Computer Communications (INFOCOM).%
      }%
    }%
  }%
}

\begin{document}

\title{
An Efficient Routing and Scheduling Framework for Asynchronous Traffic Shaping in TSN
}

\author{
\IEEEauthorblockN{
Shichang Gao\IEEEauthorrefmark{1},
Zhiwei Feng\IEEEauthorrefmark{1},
Chaoyi Rao\IEEEauthorrefmark{1},
Xi Jin\IEEEauthorrefmark{1},
Yan Wang\IEEEauthorrefmark{2},
Changqing Xia\IEEEauthorrefmark{3},
Wenjing Hou\IEEEauthorrefmark{1},
and Qingxu Deng\IEEEauthorrefmark{1}
}
\IEEEauthorblockA{
\IEEEauthorrefmark{1}School of Computer Science and Engineering, Northeastern University, China\\
\IEEEauthorrefmark{2}Liaoning University, China\\
\IEEEauthorrefmark{3}Shenyang Institute of Automation, Chinese Academy of Sciences, China
}\thanks{Zhiwei Feng (fengzw@neu.edu.cn) is the corresponding author.}
}


\maketitle
\begin{abstract}

Asynchronous Traffic Shaping (ATS) enables deterministic communication without global time synchronization, making it attractive for industrial Time-Sensitive Networking (TSN). However, ATS resource allocation remains challenging because routing and priority-queue assignment jointly determine end-to-end schedulability, creating a trade-off between schedulability and computational complexity. We present an ATS routing and scheduling framework integrating Deadline-Decomposition-Aware Route Selection (DDARS), Heuristic Adaptive Priority Assignment for ATS (HAPA-ATS), and end-to-end Repair. DDARS evaluates candidate routes using link utilization, route length, and decomposed per-hop deadline distributions. 
At each ATS instance, HAPA-ATS assigns flows to the lowest-priority queue and reassigns only flows that violate their per-hop deadlines to higher-priority queues within the hardware queue budget.
Since per-hop deadline violations do not necessarily imply end-to-end deadline misses, Repair further adjusts priority assignments for violating flows while preserving schedulability of previously schedulable flows. Experiments on representative industrial topologies show that the framework improves acceptance ratio by up to 47 percentage points over state-of-the-art methods with low computational overhead.

\end{abstract}


\input{Chap/1-introduction.tex}
\input{Chap/2-relatedwork.tex}

\input{Chap/3-systemarchitecture.tex}
\input{Chap/5-generalframework}

\input{Chap/6-experiment.tex}
\input{Chap/7-summary.tex}
\section*{Acknowledgment}

This work is supported by the National Key Research and Development Program of China‌ (2024YFF0907901), the National Natural Science Foundation of China (No. 62133014, 62673469, 62572111), and the Fundamental Research Funds for the Central Universities (No. N26SBL009). 



\bibliographystyle{IEEEtran}
\bibliography{bibtex/ref}

\end{document}

%% file: Chap/1-introduction.tex
\section{Introduction}\label{sec:introduction}

Time-Sensitive Networking (TSN) provides bounded communication latency and jitter for industrial Ethernet applications, including manufacturing, energy, and automotive systems~\cite{IEEE8021Q,yang2025performance,feng2025efficient,zhang2024time}. These guarantees are achieved through traffic regulation and per-hop scheduling, allowing real-time and best-effort flows to coexist in the same network.


Among TSN mechanisms, Asynchronous Traffic Shaping (ATS), standardized in IEEE 802.1Qcr~\cite{IEEE8021Qcr}, has attracted increasing attention because it can achieve high link utilization. Unlike the Time-Aware Shaper (TAS)~\cite{IEEE8021Qbv}, ATS combines urgency-based scheduling with interleaved regulators~\cite{specht2016urgency}, enabling per-flow shaping without global time synchronization. 
This property facilitates dynamic deployment and interoperability in wireless and virtualized networks, where synchronization errors, sporadic deterministic flows, and wireless jitter can degrade synchronous mechanisms~\cite{nasrallah2019performance,reusch2023configuration}. Therefore, ATS is particularly attractive for mobile transport~\cite{prados2021asynchronous} and TSN-over-wireless scenarios involving 5G/6G~\cite{bhattacharjee2021network} and Wi-Fi~\cite{cavalcanti2023wifi}.

ATS resource allocation, comprising route selection and priority-queue assignment, is critical to both end-to-end schedulability and computational efficiency. 
Poor resource allocation may cause deadline violations that disrupt closed-loop control and degrade 
system performance.
Although allocation can be performed offline, excessive computation time limits scalability.

Existing TSN routing methods mainly consider link-level metrics, such as link utilization and route length~\cite{alnajim2019incremental,ojewale2020routing,Wang2024LoadBalanced}, but typically overlook priority-queue contention within ATS instances. ATS priority-queue assignment has also been extensively studied. Specht \textit{et al.}~\cite{specht2017synthesis} formulate priority assignment as a Satisfiability Modulo Theories (SMT) problem, but the computational overhead of this formulation grows rapidly with network scale. 
The urgency-based fast flow scheduling algorithm~\cite{zhang2025priority} improves scalability by reassigning end-to-end-unschedulable flows to higher-priority queues, but such adjustments may cause previously schedulable flows to become unschedulable, and the affected flows are not subsequently reconsidered. Caleya-Sanchez \textit{et al.}~\cite{caleya2025flow} decompose end-to-end deadlines into per-hop deadlines and independently solve the priority-assignment problem at each hop. Although this approach reduces complexity, it may be conservative because a per-hop deadline violation does not necessarily imply an end-to-end deadline miss. Moreover, the resulting assignments may require more priority levels than the hardware supports.



Collectively, these studies address individual aspects of ATS resource allocation but leave three fundamental challenges unresolved. First, routing determines which flows contend at each ATS instance, whereas priority assignment determines their queuing delays; optimizing these decisions independently may therefore reduce schedulability. Second, separating flows across priority levels can reduce contention, but finite queue resources force multiple flows to share queues, thereby increasing interference and reducing schedulability. Third, joint routing and priority assignment constitute a combinatorial optimization problem. Exact search incurs high computational cost at scale, whereas restricting the search space or relying solely on per-hop schedulability reduces this cost but may overlook end-to-end-feasible configurations.


To address these challenges, we develop a heuristic ATS routing and scheduling framework integrating Deadline-Decomposition-Aware Route Selection (DDARS), Heuristic Adaptive Priority Assignment for ATS (HAPA-ATS), and End-to-End Repair. Our key insight is to use decomposed per-hop deadlines to guide route selection and per-hop priority assignment while retaining end-to-end delay as the final schedulability criterion. To coordinate routing and priority assignment, DDARS performs scheduling-aware route selection by tentatively assigning flows to candidate routes and evaluating route length, induced link utilization, and the resulting per-hop deadline distribution. To improve schedulability under hardware priority queue budget, HAPA-ATS initializes all flows in the lowest-priority queue at each ATS instance and increases only flows that violate their per-hop deadlines while remaining within the hardware priority-queue budget. This strategy also avoids repeated network-wide delay recomputation. To reduce the conservatism of per-hop schedulability, the framework then checks end-to-end schedulability, after which Repair selectively decreases interfering flows' priority to correct the remaining deadline violations. Each adjustment is retained only if the moved flow remains end-to-end schedulable. Simulation-based evaluations on representative topologies show that the proposed framework improves the acceptance ratio by up to 47 percentage points over the evaluated baselines while maintaining low computational overhead.

The remainder of this paper is organized as follows. Section~\ref{sec:relatedwork} reviews the related work. Section~\ref{sec:Models} presents the system model and problem statement. 
Section~\ref{sec:ourpri} introduces the ATS routing and scheduling framework.
Section~\ref{sec:experiment} reports the experimental results. Section~\ref{sec:conclusion} concludes the paper.

%% file: Chap/2-relatedwork.tex
\section{Related Work}\label{sec:relatedwork}

\subsection{Routing Strategies}

Existing TSN routing methods mainly consider link utilization and route length.
Alnajim \etal~\cite{alnajim2019incremental} select routes based on residual bandwidth and route length.
Ojewale \etal~\cite{ojewale2020routing} propose LB-DDR, which considers maximum link load and route length.
Wang \etal~\cite{Wang2024LoadBalanced} propose a load-balanced routing heuristic (LBRH), which 
minimizes pairwise link utilization differences.
However, these routing methods do not consider the per-hop deadline distributions of flows sharing an ATS instance, even though these distributions affect subsequent priority-queue assignment.
In contrast, DDARS jointly considers route length, link utilization, and the distribution of per-hop deadlines to improve ATS schedulability.

\subsection{ATS Scheduling Strategies}

Specht \etal \cite{specht2017synthesis} formulate ATS scheduling as an SMT-based synthesis problem for priority-queue assignments and further propose the Topology Rank Solver (TRS) to reduce computational complexity. Nevertheless, TRS invokes SMT for at least one ATS instance and therefore incurs high computational cost.
To reduce the computational overhead,
Zhang \textit{et al.}~\cite{zhang2025priority} propose two Urgency-Based Fast Flow Scheduling (UBFS) algorithms, Ascending-UBFS and Descending-UBFS, for ATS priority-queue assignment. UBFS first selects an unschedulable flow according to an ascending or descending ordering of flows' deadlines. 
It then sorts the hops along the selected flow’s route in ascending order of the number of other flows assigned to queues of equal or higher priority and increases the selected flow at these hops in the resulting order until the flow becomes schedulable or no further increase is available.
However, such greedy adjustments may increase interference experienced by previously schedulable flows, and flows that become unschedulable after the adjustment are not further considered. 
Reconsidering these affected flows could improve schedulability; however, UBFS may also select ineffective priority changes that do not improve the selected flow’s schedulability, resulting in additional delay recomputation.
Therefore, an efficient priority-assignment strategy should coordinate priority adjustments among affected flows while avoiding ineffective updates and redundant delay recomputation.
Caleya-Sanchez \etal~\cite{caleya2025flow} propose the Master Prioritization Algorithm (Master-PA), which decomposes each flow's end-to-end deadline into per-hop deadlines and independently invokes the ATS Prioritization Algorithm (ATS-PA) at each hop. ATS-PA initially assigns all flows to the highest-priority queue. When the per-hop deadlines are violated, ATS-PA moves the flows to a lower-priority queue and iteratively increases the priority level of the flow with the tightest per-hop deadline until all flows become schedulable or no feasible assignment exists. 
By solving each ATS instance independently, Master-PA avoids network-wide delay verification. However, determining schedulability from decomposed per-hop deadlines is conservative because violating one per-hop deadline does not necessarily imply an end-to-end deadline miss when delay slack remains at other hops. 
An end-to-end schedulability check could reduce this conservatism. 
However, ATS-PA may produce assignments that require more queues than the hardware provides, thereby limiting the practical deployability of these assignments.
In contrast, HAPA-ATS operates within the hardware queue budget.

Moreover, the methods discussed above treat routing and scheduling separately.
In contrast, our framework coordinates routing and scheduling by selecting routes intended to reduce contention among flows with tight per-hop deadlines, thereby facilitating subsequent priority-queue assignment.

%% file: Chap/3-systemarchitecture.tex
\section{Model and Problem Statement}
\label{sec:Models}

In this section, we introduce the ATS description, network model, flow model, and problem statement.

\subsection{ATS Description}\label{sec:ats-description}

ATS is an asynchronous scheduler standardized in IEEE 802.1Qcr \cite{IEEE8021Qcr}.
ATS provides an asynchronous method for processing packets at the TSN bridge output ports. This mechanism is based on the Urgency-Based Scheduler \cite{specht2016urgency} and operates in a non-preempt manner. 
In this paper, we adopt the nomenclature used in \cite{specht2016urgency}. Fig. 1 shows the ATS architecture \cite{prados2021asynchronous5G}. In this case, only one TSN bridge output port is shown, but this same architecture is repeated for all TSN bridge output ports. 
ATS consists of two stages: (i) shaped queues and (ii) priority queues. The first stage uses shaped queues with first-in, first-out (FIFO) discipline with interleaved regulation to regulate traffic with quality-of-service (QoS) requirements. Interleaved regulation prevents arbitrarily large worst-case delays because the burstiness of the flows remains constant with each hop. If network traffic exceeds the volume for which the ATS has been sized, packet losses may occur at the entry point of the first network bridge. 
Le Boudec~\cite{le2018theory} showed that applying interleaved regulation after a FIFO queue does not increase the worst-case queuing delay (WCQD).
The second stage consists of FIFO-disciplined hardware priority queues with a strict-priority transmission selection algorithm \cite{boyer2024eq}. In each of the queues, all the outputs of the shaped queues associated with the same priority level are grouped. 
Further details are available in~\cite{specht2016urgency}.

\begin{figure}[h]
    \centering
    \begin{subfigure}{0.65\linewidth}
        \centering
        \includegraphics[width=1\linewidth]{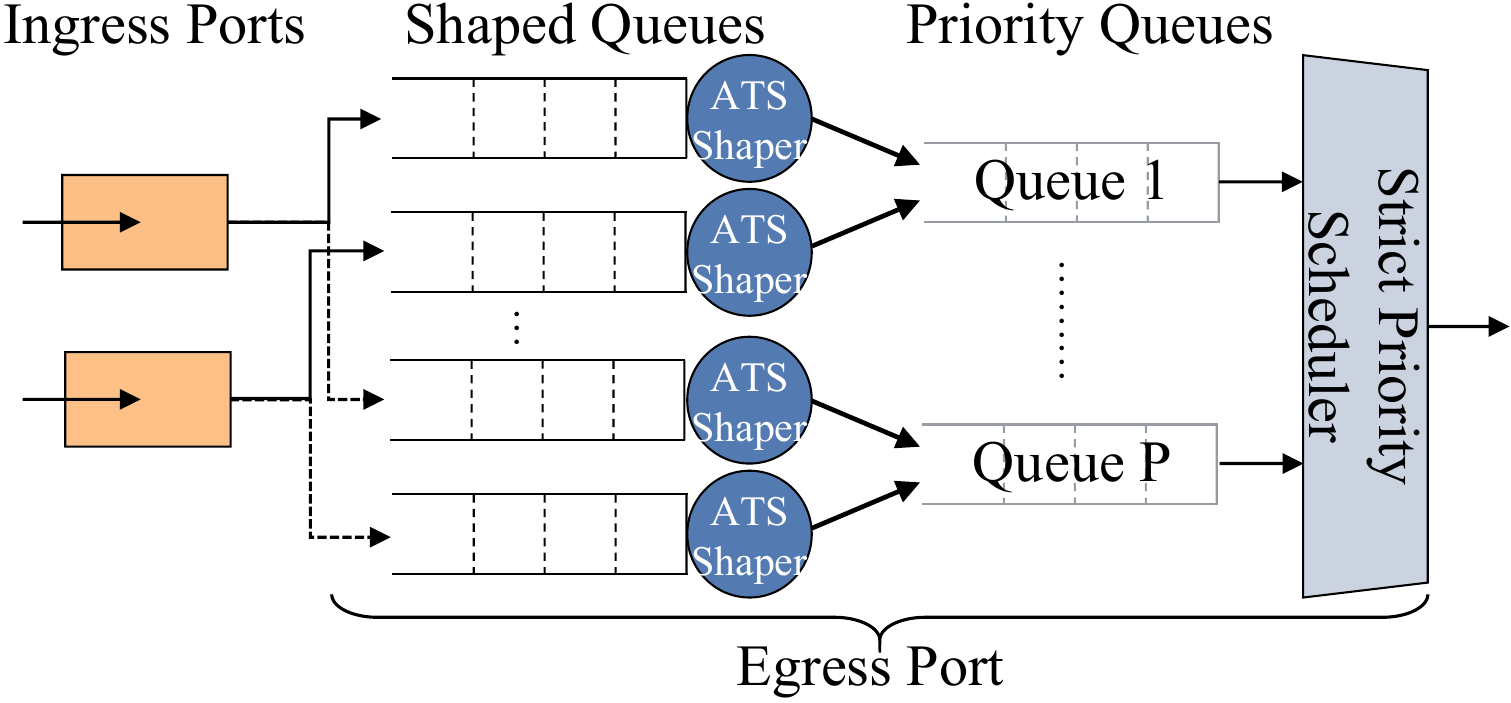}
        \caption{Architecture of an ATS instance.}
        \label{fig:ats_bridge}
    \end{subfigure}\hfill
    \begin{subfigure}{0.32\linewidth}
        \centering
        \includegraphics[width=1\linewidth]{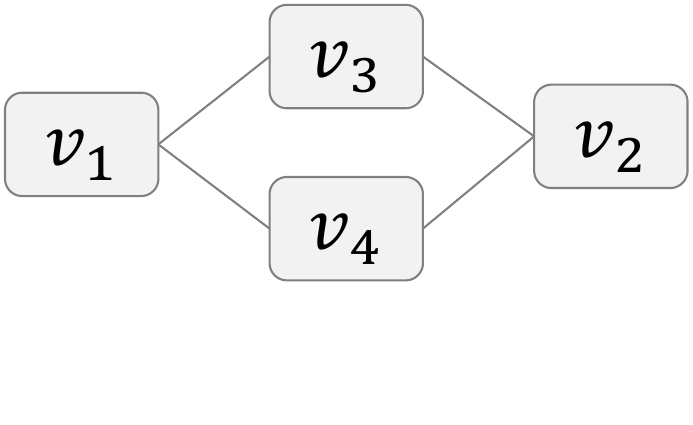}
        \caption{Topology.}
        \label{fig:topology}
    \end{subfigure}
    \caption{ATS architecture and example network topology.}
\end{figure}

\subsection{Network Model}

We model an ATS-based TSN network as a directed graph $\mathcal{G}=(\mathcal{V},\mathcal{E})$, where $\mathcal{V}$ is the set of network nodes and each $v_i \in \mathcal{V}$ is either an end-system or a TSN switch. The edge set $\mathcal{E} \subseteq \mathcal{V}\times\mathcal{V}$ represents directed physical links. For each link $\Link \in \mathcal{E}$, $\bandwidth{\Link}$ denotes its bandwidth. For instance, in \cref{fig:topology}, $\mathcal{V}=\{v_1,v_2,v_3,v_4\}$ and $\mathcal{E}=\{[v_1,v_3],[v_1,v_4],[v_3,v_2],[v_4,v_2]\}$.
Each egress port associated with an outgoing link $\Link \in \mathcal{E}$ is equipped with one ATS instance $\ATS$ and provides $S^{\Link}\in \mathbb{N}^+$ shaped queues and $P^{\Link}\in \mathbb{N}^+$ priority queues, and each shaped queue is mapped to exactly one priority queue. Each priority queue corresponds to one priority level. Without loss of generality, we index the queues by $p \in \{1,\dots,P^{\Link}\}$, where a smaller index indicates a higher priority. 
The ATS features an Internal Priority Value (IPV) parameter that allows the priority derived from a flow's Priority Code Point (PCP) to be overridden with a new internal priority.
Therefore, it is possible to configure the priority of each flow independently at each ATS instance.

\subsection{Flow Model}

Let $\flowset$ denote the flow set. Each flow $\flow{k} \in \flowset$ is characterized by a rate $\rate{k}$ and a burst size $\burst{k}$, such that its cumulative arrivals over any interval of length $t$ are upper-bounded by $\rate{k} t + \burst{k}$ \cite{specht2016urgency}. Each flow also has a maximum packet length $\packet{k}$, and we assume the leaky-bucket condition $\burst{k} \ge \packet{k}$~\cite{le2001network}.
Flow $\flow{k}$ is transmitted from its source end-system to its destination end-system along route $\route{k}$, which consists of a sequence of links. 
For a link $\Link$, the set of flows whose assigned routes contain $\Link$ is defined as
$\flowsetonlink = \{\flow{k} \in \flowset \mid \Link \in \route{k}\}$.

At each ATS instance $\ATS$ associated with link $\Link$, every flow $\flow{k}\in\flowsetonlink$ is assigned to exactly one priority queue. Let $\priority{k}$ denote the priority level (i.e., queue index) assigned to $\flow{k}$ at $\ATS$. 
We denote $\flowsetonlinkwithpriority{p}$ as the flow set assigned to priority queue $p\in\{1,...,P^{\Link}\}$ at $\ATS$.

According to~\cite{specht2016urgency}, the WCQD experienced by a flow $\flow{k}$ at ATS instance $\ATS$ when assigned to priority level $p$ is given by
\begin{small}
    \begin{equation}\label{eq:delayequation}
    \wcqdf{k}{p}
    =
    \frac{
        \sum_{\flow{h} \in \bigcup_{i=1}^{p} \flowsetonlinkwithpriority{i}} \burst{h}
        +
        \max_{\flow{h} \in \bigcup_{i=p+1}^{\prioritylevel} \flowsetonlinkwithpriority{i}} \packet{h}
    }{
        \bandwidth{\Link}
        -
        \sum_{\flow{h} \in \bigcup_{i=1}^{p-1} \flowsetonlinkwithpriority{i}} \rate{h}
    }
\end{equation}
\end{small}
Here, $\sum_{\flow{h} \in \bigcup_{i=1}^{p} \flowsetonlinkwithpriority{i}} \burst{h}$ denotes the aggregated burst of flows assigned to priority queues $1$ to $p$, and $\sum_{\flow{h} \in \bigcup_{i=1}^{p-1} \flowsetonlinkwithpriority{i}} \rate{h}$ denotes the aggregated rate of flows assigned to higher-priority queues. The term $\max_{\flow{h} \in \bigcup_{i=p+1}^{\prioritylevel} \flowsetonlinkwithpriority{i}} \packet{h}$ represents the maximum packet length among flows assigned to lower-priority queues. The maximum over an empty set is defined as zero.

The per-hop worst-case delay of a flow includes WCQD, transmission, processing, and propagation delays. The transmission delay is the ratio of the maximum packet length $\packet{k}$ to the link capacity $\bandwidth{\Link}$, i.e., $\transmissiondelay{k}=\packet{k}/\bandwidth{\Link}$. We define $t_{{proc}}$ as the processing delay and $t_{{prop}}$ as the propagation delay. The worst-case delay of $\flow{k}$ at $\ATS$ is given by \cite{specht2016urgency}:
\begin{small}
    \begin{equation}\label{eq:hopdelay}
\delaybound{k} = \wcqdf{k}{p} + \transmissiondelay{k} + t_{proc} + t_{prop}
\end{equation}
\end{small}

Each flow $\flow{k}$ is associated with an end-to-end deadline $\ddl{k}$. 
Along its route $\route{k}$, the end-to-end deadline is decomposed into per-hop deadlines, with $\localddl{k}$ denoting the per-hop deadline assigned to $\Link\in\route{k}$.
Formally,
\begin{small}
    \begin{equation}
\ddl{k} = \sum_{\Link \in \route{k}} \localddl{k}.
\label{eq:localddl_constraint}
\end{equation}
\end{small}



A flow $\flow{k}$ is per-hop schedulable if its worst-case delay $\delaybound{k}$ at each ATS instance along $\route{k}$ does not exceed the corresponding local deadline $\localddl{k}$. 
$\flow{k}$ is end-to-end schedulable if its worst-case end-to-end delay
\begin{small}
   \begin{equation}\label{eq:localddl_constraintTk}
    \EtEdelaybound{k}=\sum_{\Link \in \route{k}} \delaybound{k}
\end{equation} 
\end{small}
along $\route{k}$ does not exceed its end-to-end deadline $\ddl{k}$.

\subsection{Problem Statement}
\label{sec:problemstate}

Given the network topology $\mathcal{G}$, the flow set $\flowset$, and the available number of priority queues $P^{\Link}$ at each ATS instance, the problem is to determine a route $\route{k}$ for each flow and a priority-queue assignment $p_k^{\Link}$ at every traversed ATS instance $\ATS$ such that all flows satisfy their end-to-end deadlines without exceeding the hardware queue budget. The key challenge lies in the tight coupling between routing and queue assignment under limited queue resources, which creates a rapidly growing combinatorial search space and makes it difficult to identify a feasible solution efficiently.

%% file: Chap/5-generalframework.tex
\section{ATS Routing and Scheduling Framework}
\label{sec:ourpri}


\subsection{Overview of the Proposed Framework}\label{sec:Overall_ATS_framework}


The overall procedure is summarized in \cref{alg:main}. First, \textsf{DDARS} determines the route of each flow and decomposes its end-to-end deadline into per-hop deadlines (Line~\ref{A2L:route}); if no feasible routing solution is found, the framework returns $\emptyset$ (Line~\ref{A2L:check1}). Next, \textsf{HAPA-ATS} assigns flows on each link to priority queues according to the decomposed per-hop deadlines while respecting the hardware queue budget (Lines~\ref{A2L:pri0}--\ref{A2L:pri}). The framework then computes the worst-case end-to-end delay of each flow and identifies the end-to-end-unschedulable flows (Line~\ref{A2L:end-to-endcheck}). If no flow violates its end-to-end deadline, the framework returns the scheduling solution. Otherwise, \textsf{Repair} adjusts selected interfering flows to reduce the delay of each flow that violates its end-to-end deadline. If \textsf{Repair} eliminates all end-to-end deadline violations, the framework returns the selected routes and updated per-hop priority-queue assignments; otherwise, it returns $\emptyset$ (Lines~\ref{A2L:end-to-endadjustment0}--\ref{A2L:end1}).

\begin{figure}[ht]
    \centering
    \includegraphics[width=1\linewidth]{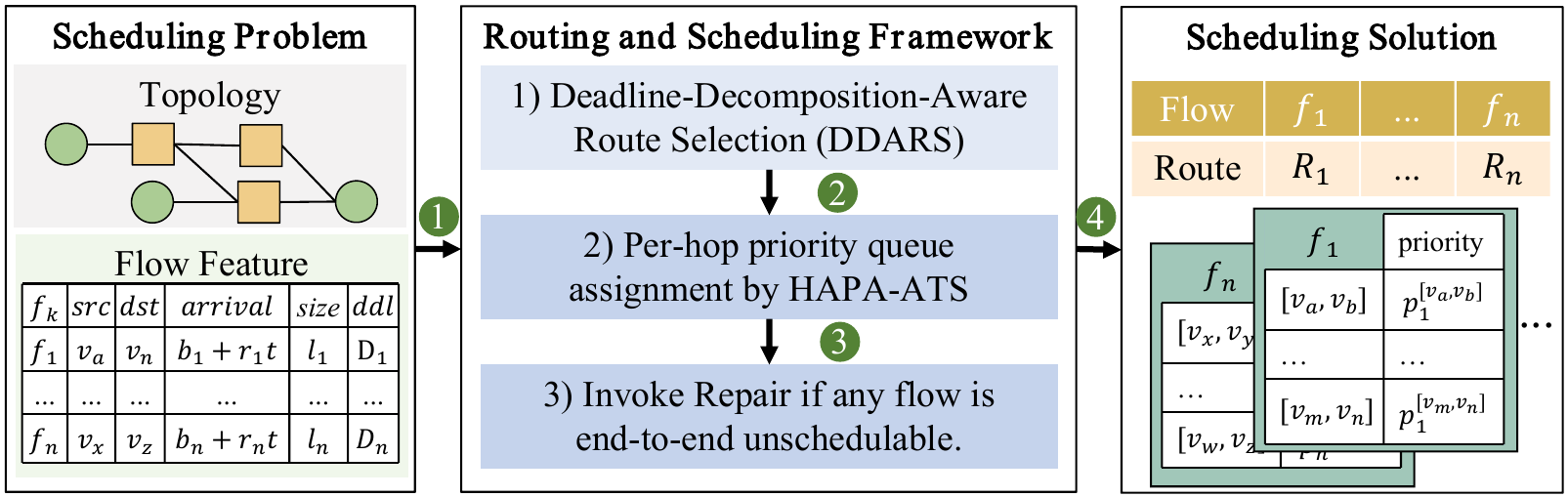}
    \caption{Overview of the ATS routing and scheduling framework.}
    \label{fig:overview}
\end{figure}

\begin{algorithm}[ht]
\caption{ATS Routing and Scheduling Framework}
\label{alg:main}
\SetAlgoLined
\begin{small}
\KwIn{$\flowset, \mathcal{G}, \{\prioritylevel\mid \Link \in \mathcal{E}\}$}
\KwOut{Scheduling solution: routes and priority-queue assignments}


\label{A2L:initddl}

\tcc{\textbf{Step 1:} Route Selection and Per-hop deadline decomposition}
    $\{\route{k}\mid \flow{k} \in \flowset\}$,  $\{\localddl{k}\mid \flow{k}\in \flowsetonlink, \Link \in \route{k}\}$, $\{\flowsetonlink\mid \Link\in\mathcal{E}\}$,
    $\gets \textsf{DDARS}(\flowset$, $\mathcal{G})$\;
    \label{A2L:route}

    \lIf{$\{\route{k}\} =\emptyset$}{\Return{$\emptyset$}}
    \label{A2L:check1}

\tcc{\textbf{Step 2:} Per-hop priority-queue assignment}
\ForEach{$\Link \in \mathcal{E}$}{
\label{A2L:pri0}
    $\left\{ \flowsetonlinkwithpriority{p} \mid 1 \leq p \leq \prioritylevel \right\}
    \gets \textsf{HAPA-ATS} (\flowsetonlink,\prioritylevel,\{\localddl{k}\mid\flow{k}\in\flowsetonlink\})$\;
}
\label{A2L:pri}

\tcc{\textbf{Step 3:} End-to-End Repair}
Compute $\EtEdelaybound{k}$ for all $\flow{k}\in\flowset$, and set
$\flowset_{unsche} = \{\flow{k} \mid \EtEdelaybound{k} > \ddl{k}\}$\;
\label{A2L:end-to-endcheck}

\If{$\flowset_{unsche}\neq\emptyset$}{
\label{A2L:end-to-endadjustment0}
    $\{\flowsetonlinkwithpriority{p}\mid\Link\in\mathcal{E},\ 1\le p\le\prioritylevel\}
    \gets \textsf{Repair}\bigl(\flowset_{unsche},
    \{\flowsetonlinkwithpriority{p}\mid\Link\in\mathcal{E},\ 1\le p\le\prioritylevel\},
    \{\ddl{k}\mid\flow{k}\in\flowset\},
    \{\route{k}\mid\flow{k}\in\flowset\}\bigr)$\;
    \label{A2L:end-to-endadjustment}

    \lIf{$\{\flowsetonlinkwithpriority{p}\}=\emptyset$}{\Return{$\emptyset$}}
}
\label{A2L:end-to-endadjustment1}
Derive priority $\priority{k}$ of each flow along its route $\route{k}$ from $\{\flowsetonlinkwithpriority{p}\mid \Link\in\mathcal{E},\,1\le p\le\prioritylevel\}$\;
\Return{$\{\route{k}\mid\flow{k}\in\flowset\}$,
$\{\priority{k}\mid \Link \in \route{k}, \flow{k}\in\flowset\}$}

\label{A2L:end1}
\end{small}
\end{algorithm}

\subsection{Deadline-Decomposition-Aware Route Selection}\label{sec:RSA}

Greedy and resource-aware routing heuristics typically select routes according to link load, residual bandwidth, and route length to improve schedulability~\cite{alnajim2019incremental,ojewale2020routing,Wang2024LoadBalanced}. 
However, these metrics do not explicitly account for the per-hop deadline characteristics of flows sharing an ATS instance. 
In ATS, route selection determines not only bandwidth usage and route length but also the flows competing for priority queues at each traversed ATS instance. 
Consequently, assigning many flows with tight per-hop deadlines to the same ATS instance may intensify competition for high-priority queues and increase their worst-case end-to-end delays, potentially making them unschedulable even when the corresponding links are lightly utilized.
To address this issue, DDARS evaluates each candidate route according to three factors: route length, link utilization, and the per-hop deadline distribution at the traversed ATS instances. 


Route length $|\route{k}|$ represents the number of ATS instances traversed by $\flow{k}$. A longer route exposes the flow to more ATS instances, thereby increasing both scheduling interference and the accumulated worst-case delay.
Link utilization represents the fraction of bandwidth consumed by routed flows. Lower utilization generally indicates less bandwidth contention and a lower scheduling burden. Following the conventional definition~\cite{Parekh1993general}, the utilization of link $\Link$ is
$
U_{\Link}
=
\frac{\sum_{\flow{i}\in\flowsetonlink}\rate{i}}
{\bandwidth{\Link}}
$.



The third factor characterizes the per-hop deadlines of flows sharing each ATS instance. These deadlines represent local scheduling requirements and guide the subsequent priority-queue assignments. 
DDARS evaluates the per-hop deadline distribution induced by each candidate route.

DDARS obtains per-hop deadlines by decomposing each routed flow's end-to-end deadline along its candidate route. 
Because deadline decomposition is orthogonal to our main contribution, we adopt representative strategies from~\cite{prados2023optimization}. 
For flow $\flow{k}$ on link $\Link\in\route{k}$, the resulting per-hop deadline is expressed in the following unified weighted form.
\begin{small}
\begin{equation}\label{eq:ddlweight}
    \localddl{k}= 
\frac{\omega_{\Link}}{\sum_{[v_x,v_y]\in\route{k}}\omega_{[v_x,v_y]}}\cdot \ddl{k},
\qquad
\Link\in\route{k},
\end{equation}
\end{small}
where $\omega_{\Link}$ denotes the decomposition weight assigned to link $\Link$ for flow $\flow{k}$.
We consider the following three deadline decomposition strategies.
\begin{enumerate}
    \item \textbf{Bandwidth-based decomposition}, where
    $\omega_{\Link}=\frac{1}{\bandwidth{\Link}}$.
    This strategy assigns a larger portion of the end-to-end deadline to links with lower bandwidth.

    \item \textbf{Utilization-based decomposition}, where
    $
    \omega_{\Link}=
    \frac{\sum_{\flow{i}\in\flowsetonlink}\rate{i}}
    {\bandwidth{\Link}} .
    $
    This strategy assigns a larger portion of the deadline to more heavily utilized links.

    \item \textbf{Equal decomposition}, where $\omega_{\Link}=1$, yielding
    $\localddl{k}=\frac{\ddl{k}}{|\route{k}|}$ for every $\Link\in\route{k}$.
\end{enumerate}

To compare per-hop deadlines across flows and ATS instances, we normalize each per-hop deadline.

\begin{definition}[Normalized per-hop deadline]
The normalized per-hop deadline of $\flow{k}$ on $\Link$ is $\eta^{\Link}_{k}
    =
    \frac{\localddl{k}}
    {D_{\max}}$,
where $
    D_{\max}
    =
    \max_{[v_x,v_y] \in \mathcal{E},\, \flow{i}\in\mathcal{F}^{[v_x,v_y]}}
    D_i^{[v_x,v_y]}
    $ 
    is the largest per-hop deadline in the network.

\end{definition}

Since all per-hop deadlines are positive,
$\eta_k^{\Link}\in(0,1]$. A smaller $\eta_k^{\Link}$ represents a tighter
per-hop deadline. Based on these normalized values, we characterize the
distribution of per-hop deadlines at each ATS instance.

\begin{definition}[Empirical distribution of normalized per-hop deadlines]
For an ATS instance associated with link $\Link$ and
$|\mathcal{F}^{\Link}|\geq 1$, the empirical distribution function of its
normalized per-hop deadlines is
\begin{small}
\begin{equation}
\label{eq:deadline-empirical-distribution}
G_{\Link}(x)
= \!\!\!
\frac{1}{|\mathcal{F}^{\Link}|}
\sum_{\flow{i}\in\mathcal{F}^{\Link}}
\mathbf{1}\{\eta_i^{\Link}\leq x\},
x\in[0,1].
\end{equation}
\end{small}
\end{definition}

Here, $\mathbf{1}\{\eta_i^{\Link}\leq x\}$ equals one if
$\eta_i^{\Link}\leq x$ and zero otherwise. Thus, $G_{\Link}(x)$ represents
the fraction of flows on $\Link$ whose normalized per-hop deadlines do not
exceed $x$.

We use the uniform distribution over $[0,1]$, with cumulative distribution function $F_0(x)=x$, as a common reference. When $G_{\Link}(x)>x$, the ATS instance contains a larger fraction of normalized per-hop deadlines below $x$ than does the uniform reference. Based on the Kolmogorov--Smirnov statistic~\cite{an1933sulla}, we define the following lower-tail score.

\begin{definition}[Lower-tail per-hop deadline score]
For an ATS instance associated with link $\Link$, its lower-tail per-hop
deadline score is
\begin{small}
    \begin{equation}
\Gamma_{\Link}^{{\mathrm{LT}}}
=
\begin{cases}
\displaystyle \!
\max\{\!\!\sup_{x\in[0,1]}
\left(G_{\Link}(x)-x\right),0\},
& |\mathcal{F}^{\Link}|>1,\\
0,
& |\mathcal{F}^{\Link}|\le 1.
\end{cases}
\end{equation}
\end{small}
\end{definition}

A larger $\Gamma_{\Link}^{\mathrm{LT}}$ indicates a greater excess of relatively tight normalized per-hop deadlines relative to the uniform reference.
In contrast, a distribution concentrated toward larger normalized per-hop deadlines produces a smaller score.
We set $\Gamma_{\Link}^{\mathrm{LT}}=0$ when at most one flow traverses the
ATS instance because concentration of the empirical distribution cannot be meaningfully estimated from a single sample.
We combine these factors to define the following scheduling-aware route-selection indicator.

\begin{definition}[Scheduling-aware route selection indicator]
For a candidate route $\route{k}$ of flow $\flow{k}$, the scheduling-aware route selection indicator is defined as
\begin{small}
   \begin{equation}
\label{eq:deltarsa}
\Delta_{\mathrm{route}}(\route{k})
=
|\route{k}|
\cdot
\max_{\Link\in\route{k}}
\frac{1+\Gamma_{\Link}^{{\mathrm{LT}}}}
{1-U_{\Link}+\epsilon},
\end{equation} 
\end{small}
where $|\route{k}|$ denotes the number of links in $\route{k}$ and $\epsilon$ is a small positive constant used to avoid division by zero.
\end{definition}

A smaller $\Delta_{\mathrm{route}}(\route{k})$ favors a shorter route with lower bottleneck utilization and a lower concentration of tight per-hop deadlines, which is intended to reduce contention for high-priority queues. DDARS therefore selects the feasible candidate route with the minimum indicator value.

The DDARS procedure is summarized in \cref{alg:deadline-routing}. DDARS first initializes the flow set $\flowsetonlink$ of each link to the empty set (Line~\ref{A3L:init}).
DDARS processes flows in non-decreasing order of their end-to-end deadlines.
For each flow $\flow{k}$, DDARS builds the candidate route set $\mathcal{R}_k$ (Lines~\ref{A3L:forflow}--\ref{A3L:enumerate}).
For each candidate route $\route{j}$, it temporarily adds $\flow{k}$ to the traversed links and updates the per-hop deadlines induced by this tentative assignment. A candidate route is discarded if the utilization of any traversed link exceeds 1; otherwise, $\Delta_{\mathrm{route}}(\route{j})$ is computed. The temporary changes are then reverted before evaluating the next route (Lines~\ref{A3L:forroute}--\ref{A3L:remove}).
If no feasible candidate remains, DDARS returns $\emptyset$. Otherwise, DDARS commits to the route with the minimum $\Delta_{\mathrm{route}}$ and updates the corresponding link flow sets (Lines~\ref{A3L:emptyroute}--\ref{A3L:commit}). After routing all flows, DDARS computes their per-hop deadlines using \cref{eq:ddlweight} and returns the selected routes, per-link flow sets, and per-hop deadlines (Lines~\ref{A3L:updateddl}--\ref{A3L:return}).

\begin{algorithm}[ht]
\caption{Deadline-Decomposition-Aware Route Selection (\textsf{DDARS})}
\label{alg:deadline-routing}
\SetAlgoLined
\begin{small}
\KwIn{$\flowset$, $\mathcal{G}$}
\KwOut{$\{\route{k}\mid \flow{k} \in \flowset\}$, 
$\{\flowsetonlink\mid \Link\in\mathcal{E}\}$, 
$\{\localddl{k}\mid \flow{k}\in \flowset,\ \Link \in \route{k}\}$}

\lForEach{$\Link \in \mathcal{E}$}{
    $\flowsetonlink \gets \emptyset$
}
\label{A3L:init}
Sort $\flow{k}\in \flowset$ in non-decreasing
order of end-to-end deadlines\;
\label{A3L:forflow}
\ForEach{$\flow{k}\in \flowset$}{
    Find all candidate routes for $\flow{k}$ and store them in $\mathcal{R}_k$\;
    \label{A3L:enumerate}

    \ForEach{$\route{j}\in\mathcal{R}_k$}{
    \label{A3L:forroute}
        Add $\flow{k}$ to $\flowsetonlink$ for each $\Link\in\route{j}$\;
        \label{A3L:add}
        Update $\localddl{i}$ for $\flow{i}\in \flowset$ by \cref{eq:ddlweight}\;
        \If{$U_{\Link}\le 1$ for all $\Link\in\route{j}$}{
        \label{A3L:utilcheck}
            Compute $\Delta_{\mathrm{route}}(\route{j})$ by \cref{eq:deltarsa}\;
            \label{A3L:metric}
        }
        \lElse{
            $\mathcal{R}_k\gets\mathcal{R}_k\setminus\{\route{j}\}$
            \label{A3L:discard}
        }

        Remove $\flow{k}$ from $\flowsetonlink$ for each $\Link\in\route{j}$\;
        \label{A3L:remove}
    }

    \lIf{$\mathcal{R}_{k} = \emptyset$}{\Return{$\emptyset$}}
    \label{A3L:emptyroute}

    $\route{k}\gets
    \arg\min_{\route{j}\in\mathcal{R}_k}
    \Delta_{\mathrm{route}}(\route{j})$\;
    \label{A3L:select}

    Add $\flow{k}$ to $\flowsetonlink$ for each $\Link\in\route{k}$\;
    \label{A3L:commit}
}

Update $\localddl{k}$ for $\flow{k}\in \flowset$ by \cref{eq:ddlweight}\;
\label{A3L:updateddl}

\Return{$\{\route{k}\mid \flow{k} \in \flowset\}$, 
$\{\flowsetonlink\mid \Link\in\mathcal{E}\}$, 
$\{\localddl{k}\mid \flow{k}\in \flowset,\ \Link \in \route{k}\}$}
\label{A3L:return}
\end{small}
\end{algorithm}

\subsection{Per-hop ATS Priority-Queue Assignment}
\label{sec:pri}

We next consider per-hop priority-queue assignment, which assigns each flow to a priority queue at every ATS instance according to its per-hop deadline.
Consider the ATS instance associated with link $\Link$, and let $\prioritylevel$ denote its number of priority queues, where Queue~1 has the highest priority.
The objective is to assign each flow $\flow{k}\in\flowsetonlink$ to one of the $\prioritylevel$ priority queues under the fixed hardware queue budget. HAPA-ATS iteratively increases the priority of flows that violate their per-hop deadlines, i.e., $\delaybound{k}>\localddl{k}$, until no such violation remains or no higher-priority queue is available.


This problem is challenging because a flow's WCQD depends on the priority-queue assignments of all flows sharing the ATS instance.
Consequently, reassigning one flow may affect the WCQDs of multiple flows, making an exhaustive search computationally expensive.
We first characterize how moving $\flow{k}$ from queue $p$ to queue $p'\neq p$ affects WCQDs.

\begin{lemma}
\label{lem:priority-increase}
Suppose that $\flow{k}\in\flowsetonlink$ is reassigned from queue \(p\) to queue \(p'\), and define the affected priority-level set as
\(I(p,p')\triangleq\{\min(p,p'),\ldots,\max(p,p')\}\).
Under the WCQD expression in \cref{eq:delayequation}, the following properties hold:
\begin{enumerate}[label=(P\arabic*)]
    \item If $p'<p$, the WCQD of $\flow{k}$ is non-increasing, whereas the WCQDs of the other flows assigned to queues in $I(p,p')$ are non-decreasing.
    \item If $p'>p$, the WCQD of $\flow{k}$ is non-decreasing, whereas the WCQDs of the other flows assigned to queues in $I(p,p')$ are non-increasing.
    \item WCQDs of flows assigned to queues outside $I(p,p')$ remain unchanged.
\end{enumerate}
\end{lemma}

\begin{proof}
Consider $p'<p$ and let
$
\mathcal{A}
=
(\bigcup_{i=p'+1}^{p}\flowsetonlinkwithpriority{i})
\setminus\{\flow{k}\}.
$
For $\flow{k}$, moving from queue $p$ to queue $p'$ removes
$
\sum_{\flow{h}\in\mathcal{A}}\burst{h}
$
from the accumulated burst term.
The lower-priority blocking term can increase by at most
$
\max_{\flow{h}\in\mathcal{A}}\packet{h}
\leq
\sum_{\flow{h}\in\mathcal{A}}\burst{h}.
$
Hence, the numerator of \cref{eq:delayequation} does not increase.
The higher-priority rate term also does not increase, so the denominator does not decrease.
Therefore,
$
{\wcqdf{k}{p'}}
\leq
\wcqdf{k}{p}.
$
Now consider another flow $\flow{j}$ assigned to queue $t\in\{p',\ldots,p\}$.
For $p'\leq t<p$, the accumulated burst term increases by $\burst{k}$, while the blocking term decreases by at most $\packet{k}$.
Thus, its numerator changes by at least
$
\burst{k}-\packet{k}\geq0.
$
For $t=p$, the numerator remains unchanged.
Moreover, the higher-priority rate term is unchanged for $t=p'$ and increases by $\rate{k}$ for $p'<t\leq p$.
Therefore,
$
{\wcqdf{j}{t}}'
\geq
\wcqdf{j}{t},
t\in\{p',\ldots,p\},
$
which proves (P1).
When $p'>p$, applying (P1) to the inverse reassignment from $p'$ to $p$ reverses the inequalities, proving (P2).
Finally, for $t<\min\{p,p'\}$ or $t>\max\{p,p'\}$, $\flow{k}$ remains on the same side of queue $t$ before and after the reassignment.
Therefore, all terms in \cref{eq:delayequation} remain unchanged, proving (P3).
\end{proof}

According to \cref{lem:priority-increase}, reassigning an unschedulable flow to a higher-priority queue cannot increase its own WCQD but may increase the WCQDs of other flows in the affected priority levels. 
Therefore, we reassign all unschedulable flows in the same queue to the next higher priority level simultaneously to reduce these WCQDs. 
To identify assignments in which flows remain schedulable at lower priorities and avoid unnecessarily occupying high-priority queues that might be needed by flows with tighter per-hop deadlines, each reassignment increases the selected flows by only one priority level.
Moreover, because a one-level increase changes the interference only for flows in the source and destination queues, HAPA-ATS recomputes the WCQDs only for flows in these two queues, thereby reducing the cost of WCQD reevaluation.

\begin{algorithm}[h]
\caption{Per-hop Heuristic Adaptive Priority Assignment for ATS (\textsf{HAPA-ATS})}
\label{alg:ppa-offline}
\SetAlgoLined
\begin{small}
    
\KwIn{$\flowsetonlink$, $\prioritylevel$, $\{\localddl{k}\mid\flow{k}\in\flowsetonlink\}$}
\KwOut{$\left\{ \flowsetonlinkwithpriority{p} \mid 1 \leq p \leq \prioritylevel \right\}$}
\tcc{Initialize variables}
\lFor{$p = 1$ \KwTo $\prioritylevel$}{
\label{A1L:initial2}
    $\flowsetonlinkwithpriority{p} \gets \emptyset$
}
\label{A1L:initial3}
$\flowsetonlinkwithpriority{P^{[v_a,v_b]}}\gets \flowsetonlinkwithpriority{P^{[v_a,v_b]}}\cup \flowsetonlink$\;
\label{A1L:initial4}

\tcc{Assign priority queue}
\ForEach{$p \in \{\prioritylevel, \prioritylevel-1, \dots, 1\}$}{
\label{A1L:increase0}
    \While{true}{
        \label{A1L:Repeat1}
        $\flowset_{unsche} \gets \emptyset$\;
        \label{A1L:getunscheflow1}
        \ForEach{$\flow{k} \in \flowsetonlinkwithpriority{p}$}{
            Calculate $\delaybound{k}$ by \cref{eq:hopdelay}\;
            \label{A1L:caldelay}
            \lIf{$\delaybound{k}>\localddl{k}$}{
                \label{A1L:addunsche1}
                $\flowset_{unsche} \gets \flowset_{unsche} \cup \{\flow{k}\}$\label{A1L:addunsche2}
            }
            \label{A1L:nosolution}
        }
        \label{A1L:getunscheflow2}

        \lIf{$\flowset_{unsche}=\emptyset$}{
            \label{A1L:queuefinish0}
            \textbf{break}
        }\label{A1L:queuefinish1}

        \lIf{$p=1$
        }{
            \label{A1L:infeasible0}
            \textbf{break}
        }\label{A1L:infeasible1}

        $\flowsetonlinkwithpriority{p}\gets \flowsetonlinkwithpriority{p}\setminus \flowset_{unsche}$\;
        \label{A1L:increase1}
        $\flowsetonlinkwithpriority{p-1}\gets \flowsetonlinkwithpriority{p-1}\cup \flowset_{unsche}$\;
        \label{A1L:increase2}
    }
    \label{A1L:Repeat2}
}

\Return{$\{ \flowsetonlinkwithpriority{p} \mid 1 \leq p \leq \prioritylevel \}$}
\label{A1L:finalcheck2}
\label{A1L:return2}
\end{small}
\end{algorithm}


Based on these observations, we propose HAPA-ATS in \cref{alg:ppa-offline}. The algorithm
initializes all priority queue flow sets, and assigns all flows in $\flowsetonlink$ to the lowest-priority queue (Lines~\ref{A1L:initial2}--\ref{A1L:initial4}). HAPA-ATS then processes the queues in descending index order, from $\prioritylevel$ to $1$ (Line~\ref{A1L:increase0}). For each queue $p$, HAPA-ATS computes $\delaybound{k}$ using \cref{eq:hopdelay} and collects flows with $\delaybound{k}>\localddl{k}$ in $\flowset_{unsche}$ (Lines~\ref{A1L:Repeat1}--\ref{A1L:getunscheflow2}). If $\flowset_{unsche}=\emptyset$, HAPA-ATS proceeds to the next higher-priority queue (Line~\ref{A1L:queuefinish0}). If $p=1$, no further increase is possible and the loop terminates (Line~\ref{A1L:infeasible0}); otherwise, all flows in $\flowset_{unsche}$ are moved from queue $p$ to queue $p-1$ (Lines~\ref{A1L:increase1}--\ref{A1L:increase2}). Finally, the algorithm returns $\{\flowsetonlinkwithpriority{p}\mid 1\le p\le\prioritylevel\}$ (Line~\ref{A1L:return2}).

\textbf{Toy Example.}
We illustrate the execution of \cref{alg:ppa-offline} using an ATS instance with four priority queues. 
Four flows traverse this instance, and their parameters are listed in \cref{tab:motivation_params_single_ats}.

\begin{table}[ht]
    \centering
    \caption{Parameters of the HAPA-ATS toy example.}
    \label{tab:motivation_params_single_ats}
    \scriptsize
    \renewcommand{\arraystretch}{0.75}
    \begin{tabular*}{\linewidth}{@{\extracolsep{\fill}}ccccc}
        \toprule
        $\flow{k}$ 
        & $\rate{k}$ (Mb/s) 
        & $\burst{k}$ (bytes) 
        & $\packet{k}$ (bytes) 
        & $\localddl{k}$ ($\mu$s) \\
        \midrule
        $\flow{1}$ & 16 & 100 & 64 & 30 \\
        $\flow{2}$ & 10 & 100 & 100 & 47 \\
        $\flow{3}$ & 10 & 100 & 64 & 50 \\
        $\flow{4}$ & 20 & 200 & 100 & 100 \\
        \midrule
        \multicolumn{5}{c}{$C=100~\mathrm{Mb/s},\quad t_{\mathrm{proc}}=0,\quad t_{\mathrm{prop}}=0$} \\
        \bottomrule
    \end{tabular*}
\end{table}

\begin{figure}[ht]
    \centering
        \includegraphics[width=0.8         \linewidth]{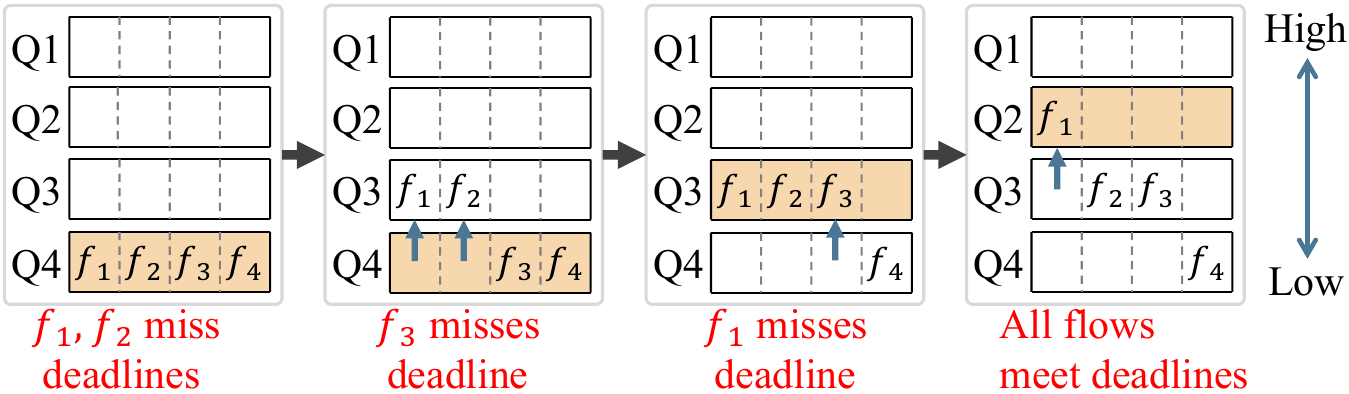}
        \caption{Execution of HAPA-ATS in a toy example with four priority queues; Q1 denotes Queue 1.}
        \label{fig:designexample}
\end{figure}

\cref{fig:designexample} shows the processing steps.
HAPA-ATS first places all flows in the lowest-priority queue. 
After computing the delay bounds of all flows in Queue~4, HAPA-ATS finds that
$\delaybound{1}\!\approx\!45~\mu s>\localddl{1}\!=\!30~\mu s$ and
$\delaybound{2}\!\approx\!48~\mu s>\localddl{2}\!=\!47~\mu s$,
while
$\delaybound{3}\!\approx\!45~\mu s\le \localddl{3}\!=\!50~\mu s$ and
$\delaybound{4}\!\approx\!48~\mu s\le \localddl{4}\!=\!100~\mu s$.
Therefore, $\flow{1}$ and $\flow{2}$ violate their per-hop deadlines in Queue~4.
HAPA-ATS moves $\flow{1}$ and $\flow{2}$ to Queue~3. 
After re-evaluating Queue~4, HAPA-ATS finds that $\flow{3}$ violates its deadline and moves it to Queue~3. A subsequent evaluation confirms that $\flow{4}$ satisfies its per-hop deadline. HAPA-ATS then proceeds to Queue 3.
In Queue~3, only $\flow{1}$ violates its deadline and HAPA-ATS moves it to Queue~2; $\flow{2}$ and $\flow{3}$ remain schedulable in Queue~3. $\flow{1}$ satisfies its deadline in Queue~2. Since Queue~1 is empty, HAPA-ATS terminates with $\flowsetonlinkwithpriority{1}\!=\!\emptyset$, $\flowsetonlinkwithpriority{2}\!=\!\{\flow{1}\}$, $\flowsetonlinkwithpriority{3}\!=\!\{\flow{2},\flow{3}\}$, and $\flowsetonlinkwithpriority{4}\!=\!\{\flow{4}\}$.


\textbf{Discussion on HAPA-ATS Design and Effectiveness.}
HAPA-ATS 
reassigns only flows that violate their per-hop deadlines to the next higher priority level. 
This increase-only strategy retains schedulable flows in lower-priority queues whenever possible and reduces unnecessary occupation of high-priority queues under the hardware queue budget. 
Moreover, once HAPA-ATS completes processing a queue, the schedulability of flows in previously processed queues is preserved.
Each reassignment advances the selected flows by one priority level, thereby limiting the affected queues and avoiding unnecessary delay recomputation.
If deadline violations remain in Queue 1, no further increase is possible, and HAPA-ATS returns the current priority-queue assignment.

\subsection{End-to-End Repair Algorithm}\label{sec:end-to-endcheck}

After HAPA-ATS is applied to each link, the resulting priority-queue assignment is further checked against the end-to-end deadlines.
Such end-to-end repair is non-trivial, as it involves a trade-off between reducing unschedulable flows and preserving the schedulability of previously schedulable flows.


We address this trade-off as follows. The repair procedure considers only end-to-end schedulable flows that interfere with the current unschedulable flow (i.e., target flow) as candidate flows, avoiding priority reassignment across all flows. 
Each candidate flow is reassigned to a lower-priority queue to reduce its interference with the target flow. According to \cref{lem:priority-increase}, such a reassignment may increase the delay of the moved flow while reducing the interference experienced by the target flow. Therefore, the change is retained only if the reassigned flow remains end-to-end schedulable; otherwise, it is rolled back. 

The complete end-to-end repair algorithm is presented in \cref{alg4:end-to-endadjustment}. \textsf{Repair} repeatedly selects an end-to-end unschedulable flow $\flow{k}$ and examines the ATS instances along $\route{k}$ (Lines~\ref{A4L:while}--\ref{A4L:forlink}). 
At each instance, \textsf{Repair} constructs $\flowset_{\mathrm{intf}}^{\Link}$, containing end-to-end schedulable flows whose priorities are no lower than that of $\flow{k}$ and that are not in the lowest-priority queue. 
Moving these flows to lower-priority queues can reduce their interference with $\flow{k}$ (Line~\ref{A4L:candidate}). The candidates are sorted by descending queue index and then by descending slack $D_j-T_j$, so that lower-priority flows with greater slack are considered first (Line~\ref{A4L:sort}). Each candidate $\flow{j}$ is tentatively moved to $\max\{\priority{k},\priority{j}+1\}$, the nearest lower-priority queue that reduces its interference with $\flow{k}$, and the move is rolled back if $\flow{j}$ violates its end-to-end deadline (Lines~\ref{A4L:forj}--\ref{A4L:trymove}). Once $\flow{k}$ becomes schedulable, it is removed from $\flowset_{unsche}$ and its repair terminates (Lines~\ref{A4L:fixedcheck}--\ref{A4L:breaklink}). If it remains unschedulable after all candidates along $\route{k}$ are examined, the algorithm returns $\emptyset$ (Line~\ref{A4L:fail}). 
Finally, \textsf{Repair} updates $\flowsetonlinkwithpriority{p}=\{\flow{k}\in\flowsetonlink\mid\priority{k}=p\}$ and returns the resulting priority-queue assignment (Lines~\ref{A4L:return0}--\ref{A4L:return}).

\begin{algorithm}[ht]
\caption{End-to-End repair algorithm (\textsf{Repair})}
\label{alg4:end-to-endadjustment}
\SetAlgoLined
\begin{small}
\KwIn{$\flowset_{unsche}$, 
$\{\flowsetonlinkwithpriority{p}\mid\Link\in\mathcal{E},\ 1\le p\le\prioritylevel\}$, 
$\{\ddl{k}\mid\flow{k}\in\flowset\}$,
$\{\route{k}\mid\flow{k}\in\flowset\}$}
\KwOut{$\{\flowsetonlinkwithpriority{p}\mid\Link\in\mathcal{E},\ 1\le p\le\prioritylevel\}$}

\While{$\flowset_{unsche}\neq\emptyset$}{
\label{A4L:while}
    Select $\flow{k}\in\flowset_{unsche}$\;
    \label{A4L:selectk}

    \ForEach{$\Link \in \route{k}$}{
    \label{A4L:forlink}
        $
        \flowset_{\mathrm{intf}}^{\Link}
        \gets
        \{
        \flow{j}\in\flowsetonlink
        \mid
        \priority{j}\le \priority{k},
        \priority{j}<\prioritylevel,
        \EtEdelaybound{j}\le\ddl{j}
        \}
        $\;
        \label{A4L:candidate}

        Sort $\flowset_{\mathrm{intf}}^{\Link}$ in descending order of $\priority{j}$, and break ties by descending slack $\ddl{j}-\EtEdelaybound{j}$\;
        \label{A4L:sort}

        \ForEach{$\flow{j}\in\flowset_{\mathrm{intf}}^{\Link}$}{
        \label{A4L:forj}
            Tentatively reassign $\flow{j}$ to priority level $\max\{\priority{k},\priority{j}\!+\!1\}$ with rollback if $\EtEdelaybound{j}>\ddl{j}$\;
            \label{A4L:trymove}

            \If{$\EtEdelaybound{k}\le\ddl{k}$}{
            \label{A4L:fixedcheck}
                $\flowset_{unsche}\gets\flowset_{unsche}\setminus\{\flow{k}\}$\;
                \label{A4L:removeunsche}
                \textbf{break}\;
                \label{A4L:breakflow}
            }
        }

        \lIf{$\flow{k}\notin\flowset_{unsche}$}{\textbf{break}}
        \label{A4L:breaklink}
    }

    \lIf{$\flow{k}\in\flowset_{unsche}$}{\Return{$\emptyset$}}
    \label{A4L:fail}
}
Update the priority-queue assignment sets $\{
\flowsetonlinkwithpriority{p}\}$\;
\label{A4L:return0}

\Return{$\{\flowsetonlinkwithpriority{p}\mid\Link\in\mathcal{E},\ 1\le p\le\prioritylevel\}$}
\label{A4L:return}
\end{small}
\end{algorithm}

%% file: Chap/6-experiment.tex
\section{Performance Evaluation}
\label{sec:experiment}

We evaluate the proposed framework through simulations and hardware testbed experiments.
\subsection{Simulation Evaluation}
\label{sec:simulation-evaluation}
We implement all algorithms in Python 3.11 and evaluate them on a workstation equipped with an Intel Core i7-12700 CPU running at 2.10 GHz and 32 GB of RAM.

\textbf{Network Settings.}
We consider the Star, Ring, Line, and NASA Orion Crew Exploration Vehicle (CEV) topologies \cite{zhao2022quantitative}. The Star, Ring, and Line topologies each contain five switches and five end systems, and all links operate at $1~\mathrm{Gb/s}$.
The CEV topology comprises 31 end systems and 15 switches. The access and aggregation links operate at $1~\mathrm{Gb/s}$, and core links operate at $2.5~\mathrm{Gb/s}$.
Each ATS instance supports eight priority queues; the propagation delay is \(2~\mathrm{ns}\), and the processing delay is \(1.9~\mu\mathrm{s}\).

\textbf{Flow Settings.}
We adopt a composite flow model adapted from~\cite{zhang2025priority,caleya2025flow} to represent typical industrial traffic and delay requirements. Flow deadlines and rates are uniformly sampled from $[0.1,10]~\mathrm{ms}$ and $[1,10]~\mathrm{Mb/s}$, respectively. Burst sizes and maximum packet lengths are uniformly sampled from $[1{,}000, 4{,}000]$ bytes and $[64, 1{,}500]$ bytes, subject to $\burst{k}\geq\packet{k}$. Each flow's source--destination pair is randomly selected from the end systems.


\subsubsection{Deadline-Decomposition-Aware Route Selection}
\label{exp:routing}

\begin{figure}[ht]
    \centering
    \includegraphics[width=1\linewidth]
    {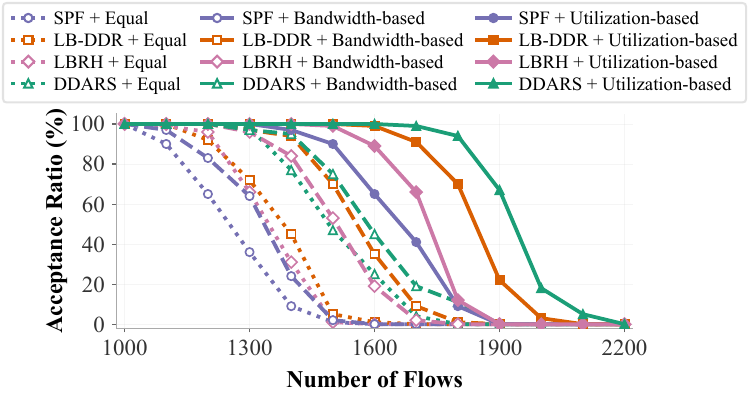}
    \caption{Acceptance ratios of different routing and deadline
    decomposition configurations.}
    \label{fig:3rsa}
\end{figure}

We compare {DDARS} with shortest path first (SPF)~\cite{dijkstra_note_1959}, LB-DDR~\cite{ojewale2020routing}, and LBRH~\cite{Wang2024LoadBalanced}. Each routing method is combined with the equal, bandwidth-based, and utilization-based deadline decomposition strategies, yielding 12 configurations. {HAPA-ATS} (\cref{alg:ppa-offline}) and {REPAIR} (\cref{alg4:end-to-endadjustment}) are applied to the routes and per-hop deadlines generated by each configuration.
We evaluate the acceptance ratio (the proportion of cases in which all flows satisfy their end-to-end deadlines) under increasing numbers of flows. 
We consider only the CEV topology in this experiment because the other topologies do not provide multiple candidate routes under the evaluated setup.
The results are shown in \cref{fig:3rsa}. 
We vary the number of flows from 1,000 to 2,200 in increments of 100 and generate 100 independent flow sets at each scale.
As the flow count increases, the acceptance ratio decreases because of greater resource contention. 
Under every deadline decomposition strategy, DDARS consistently achieves the highest acceptance ratio and outperforms LB-DDR by up to 45 percentage points. 
This improvement arises because DDARS considers both link utilization and the concentration of tight-deadline flows during route selection, thereby reducing contention among flows with tight per-hop deadlines. 
Among the three strategies, utilization-based decomposition achieves the highest observed instance acceptance ratio, indicating that link utilization provides a useful proxy for the scheduling burden under the evaluated settings.
We therefore use it as the default strategy in the following experiments.

\subsubsection{Effectiveness of HAPA-ATS and End-to-End Repair}
\label{exp2:hapaats-repair}

\begin{figure}[ht]
    \centering
    \includegraphics[width=0.85\linewidth]
    {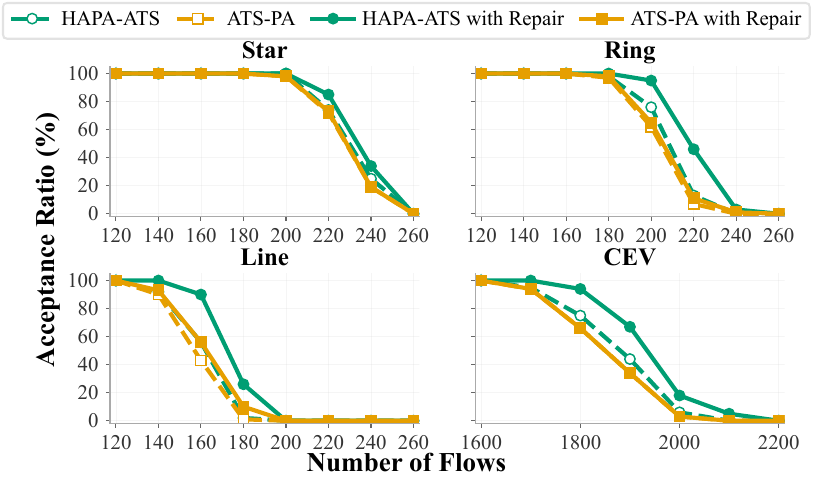}
    \caption{Acceptance ratios of HAPA-ATS and ATS-PA with and without
    end-to-end repair.}
    \label{fig:haparepair}
\end{figure}

We compare HAPA-ATS with ATS-PA~\cite{caleya2025flow} using the routes and per-hop deadlines generated by DDARS. 
We evaluate four configurations: HAPA-ATS, HAPA-ATS with Repair, ATS-PA, and ATS-PA with Repair.
The results are shown in \cref{fig:haparepair}. 
Before Repair, HAPA-ATS achieves acceptance ratios at least as high as those of ATS-PA.
This difference is mainly attributable to the fact that ATS-PA may produce priority-queue assignments that require more queues than the hardware provides, thereby making the corresponding configurations infeasible.
HAPA-ATS with Repair achieves instance acceptance ratios up to 15, 35, 34, and 33 percentage points higher than ATS-PA with Repair on the Star, Ring, Line, and CEV topologies, respectively.
HAPA-ATS enforces the hardware queue budget during priority-queue assignment, allowing the repair algorithm to operate on queue-compliant configurations and recover more end-to-end unschedulable flows.

We further compare the queue distributions generated by HAPA-ATS and ATS-PA. 
The \emph{rate distribution} $\rho(p)$ is defined as the proportion of the aggregate flow rate assigned to queue $p$ across all ATS instances: $\rho(p)
=
\frac{
\sum_{\Link \in \mathcal{E}}
\sum_{\flow{k} \in \flowsetonlinkwithpriority{p}}
\rate{k}
}{
\sum_{\Link \in \mathcal{E}}
\sum_{\flow{k} \in \flowsetonlink}
\rate{k}
}
\times 100\%.$
\Cref{tab:queue-load-distribution} reports the results under the same experimental settings as \cref{fig:haparepair}, averaged over all schedulable test cases across all flow scales and four topologies.
HAPA-ATS assigns $89.36\%$--$96.34\%$ of the traffic to Queues~5--8, whereas ATS-PA assigns $86.95\%$--$93.64\%$ to Queues~1--4. This difference results from their opposite priority-queue assignment directions. HAPA-ATS initializes all flows in the lowest-priority queue and reassigns only per-hop unschedulable flows to higher-priority queues. Flows satisfying their per-hop deadlines therefore remain at lower-priority levels. In contrast, ATS-PA~\cite{caleya2025flow} initializes all flows in the highest-priority queue and progressively introduces lower-priority levels while reassigning flows with the smallest per-hop deadlines to higher-priority queues. Consequently, HAPA-ATS avoids unnecessary high-priority occupation.

\begin{table}[ht]
    \centering
    \caption{Rate distribution in Queue p (\%).}
    \label{tab:queue-load-distribution}
    \scriptsize
    \renewcommand{\arraystretch}{0.9}
    \setlength{\tabcolsep}{3.5pt}
    \begin{tabular}{llrrrrrrrr}
        \toprule
        {Method} & {Topology}
        & {$\rho(1)$} & {$\rho(2)$} & {$\rho(3)$} & {$\rho(4)$}
        & {$\rho(5)$} & {$\rho(6)$} & {$\rho(7)$} & {$\rho(8)$} \\
        \midrule
        
        \multirow{4}{*}{HAPA-ATS}
        & CEV  & 0.26 & 0.38 & 0.75 & 2.27 & 7.94 & 18.38 & 26.86 & 43.16 \\
        & Star & 1.72 & 1.44 & 2.23 & 5.25 & 10.38 & 16.51 & 19.94 & 42.53 \\
        & Ring & 1.24 & 1.06 & 1.53 & 3.63 & 8.02 & 15.52 & 22.51 & 46.48 \\
        & Line & 0.77 & 1.93 & 3.08 & 4.43 & 7.77 & 12.69 & 22.47 & 46.84 \\

        \midrule
        
        \multirow{4}{*}{ATS-PA}
        & CEV  & 12.01 & 27.78 & 33.23 & 20.62 & 4.91 & 1.05 & 0.32 & 0.08 \\
        & Star & 19.25 & 31.75 & 20.69 & 15.99 & 7.91 & 2.68 & 1.17 & 0.57 \\
        & Ring & 22.00 & 36.76 & 22.22 & 12.37 & 4.47 & 1.31 & 0.55 & 0.33 \\
        & Line & 19.47 & 40.44 & 16.22 & 10.82 & 6.07 & 3.80 & 2.18 & 1.00 \\

        \bottomrule
    \end{tabular}
\end{table}

\subsubsection{Comparison with Existing ATS Scheduling Methods}
\label{sec:framework-comparison}

\begin{figure}[ht]
    \centering
    \includegraphics[width=0.9\linewidth]
    {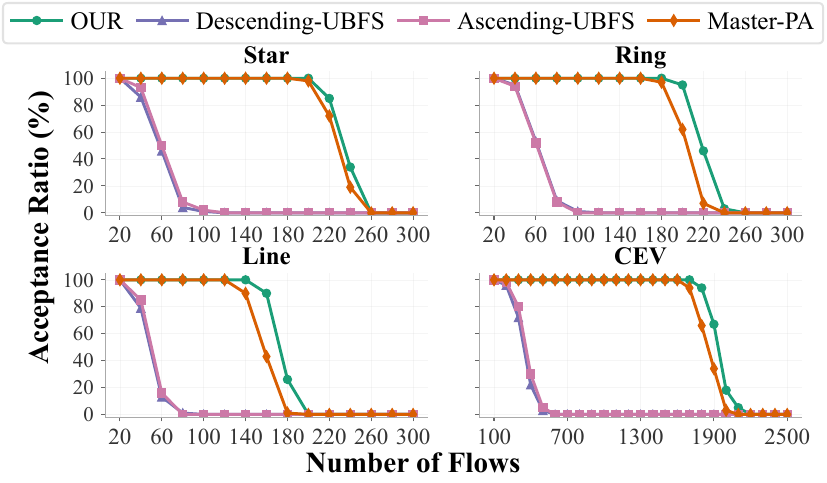}
    \caption{Acceptance ratios of different ATS scheduling methods across four topologies.}
    \label{fig:shcedulability}
\end{figure}

We compare the complete proposed framework, denoted by OUR in the figures, with Master-PA~\cite{caleya2025flow}, Ascending-UBFS and Descending-UBFS~\cite{zhang2025priority}.
For a fair comparison, all methods use the routes generated by DDARS.
A configuration that exceeds this budget is classified as infeasible under the hardware queue budget.
We compare the acceptance ratios of the methods across the four topologies
under increasing flow scales. The results are shown in \cref{fig:shcedulability}. 
The acceptance ratios of all methods decrease as the number of flows
increases because of increasing resource contention. Ascending-UBFS and
Descending-UBFS achieve lower acceptance ratios because their greedy
procedures do not reconsider previously schedulable flows that become
unschedulable after subsequent priority changes.
Compared with Master-PA, the proposed framework improves the acceptance ratio by up to 15, 39, 47, and 33 percentage points on the Star, Ring, Line, and CEV topologies, respectively.
These results demonstrate the benefits of combining
our per-hop priority-queue assignment with end-to-end repair.

We finally compare the computational overhead of the scheduling methods, including routing time. \Cref{tab:baseline-execution-time}  reports the average computational overhead over 100 cases for each topology.
Within each test case, all methods are evaluated using the same flow set and flow parameters consistent with \cref{fig:shcedulability}.
The proposed framework and Master-PA exhibit substantially lower computational overhead than Ascending-UBFS and Descending-UBFS because both solve the priority-assignment problem independently at each ATS instance.
The proposed framework incurs only $0.7\%$--$3.5\%$ more computational overhead than Master-PA.
This small difference indicates that the end-to-end repair procedure introduces limited overhead, as it examines only end-to-end-unschedulable target flows and their interfering candidates instead of globally reoptimizing all priority assignments.
Consequently, the proposed framework achieves higher schedulability while maintaining computational overhead comparable to Master-PA.

\begin{table}[ht]
    \centering
    \caption{Average computational overhead (s) with 60 flows on Star, Ring, and Line, and 400 flows on CEV. 
    }
    \label{tab:baseline-execution-time}
    \scriptsize
    \renewcommand{\arraystretch}{0.9}
    \begin{tabular*}{\linewidth}{@{\extracolsep{\fill}}lcccc}
        \toprule
        Methods
        & Star
        & Ring
        & Line
        & CEV \\
        \midrule
        OUR
        & 0.03776
        & 0.05671
        & 0.04513
        & 1.49589 \\

        Master-PA
        & 0.03649
        & 0.05545
        & 0.04385
        & 1.48498 \\
        
        Descending-UBFS
        & 0.16554
        & 0.17026
        & 0.26253
        & 5.43605 \\

        Ascending-UBFS
        & 0.15956
        & 0.16462
        & 0.28995
        & 5.65778 \\

        
        \bottomrule
    \end{tabular*}
\end{table}

\subsection{Hardware Testbed Evaluation}
\label{sec:hardware-evaluation}

\begin{figure}[ht]
    \centering
    \includegraphics[width=0.4\linewidth]{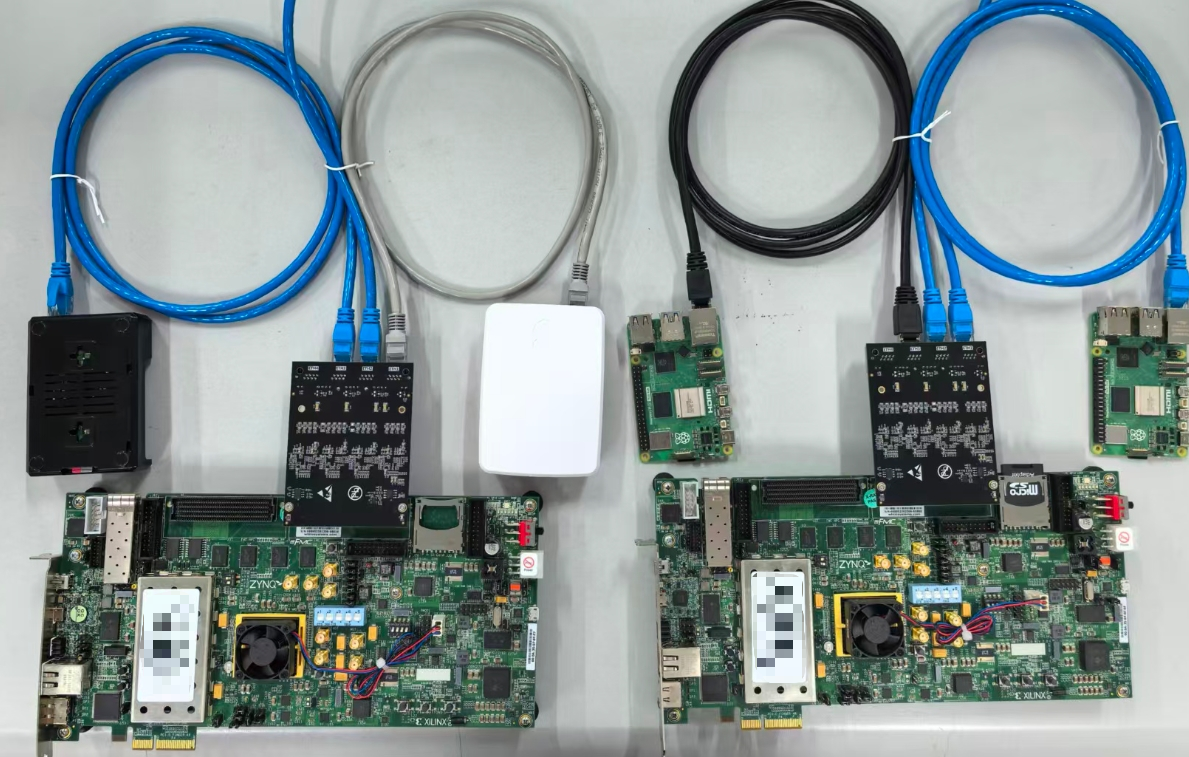}
    \caption{ATS network testbed.}
    \label{fig:testbed}
\end{figure}

\textbf{Hardware and Network Settings.}
In \cref{fig:testbed}, the testbed comprises two interconnected Xilinx Zynq-7000 SoC ZC706 boards running the
AIST-TSN Switch~\cite{ahmed2024hardware}, each connected to two Raspberry Pi~5 end-systems, and a laptop for deploying ATS configurations. All links operate at 1~Gb/s, and the switch implementation supports up to 15 flows and 2 priority queues.

\textbf{Flow Settings.}
We evaluate 2--15 flows.
The Raspberry Pi~5 end-systems generate flows whose rates, burst sizes, deadlines, and maximum packet sizes are uniformly sampled from $0.19$--$19.8$~Mb/s, $767$--$5{,}985$~bytes, $0.109$--$5.92$~ms, and $192$--$1{,}420$~bytes, respectively.

\begin{figure}[ht]
  \centering
  \begin{minipage}[t]{0.25\textwidth}
    \centering
    \includegraphics[width=\textwidth]{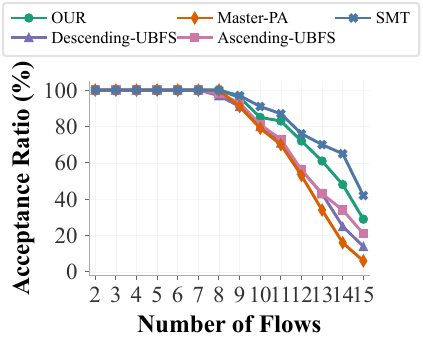}
    \caption{Acceptance ratios of different ATS scheduling methods in the testbed.}
    \label{fig:testbedsche}
  \end{minipage}
  \hfill
  \begin{minipage}[t]{0.22\textwidth}
    \centering
    \includegraphics[width=\textwidth]{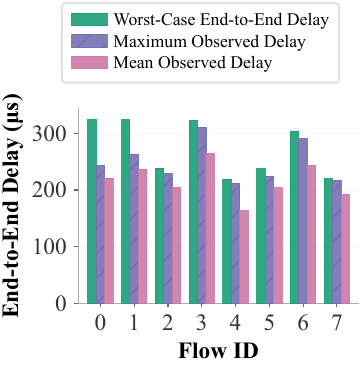}
    \caption{Worst-case and observed end-to-end delays.
    }
    \label{fig:testbeddelay}
  \end{minipage}
\end{figure}

\textbf{Results.}
The hardware evaluation aims to verify whether the generated ATS configurations can be deployed on real hardware and satisfy end-to-end timing requirements. We compare the proposed framework with the SMT-based solution~\cite{specht2017synthesis} and the methods evaluated in \cref{sec:framework-comparison}. In \cref{fig:testbedsche}, SMT achieves the highest acceptance ratio, while the proposed framework achieves comparable schedulability and outperforms the heuristic baselines.
We select one schedulable solution generated by OUR for the eight-flow setting in \cref{fig:testbedsche} and deploy its configuration on the testbed. Under this fixed configuration, we conduct 100 transmission and reception trials for each flow and record the corresponding end-to-end delays. We report the maximum and mean observed delays and compare them with the computed worst-case end-to-end delay of each flow.
All flows satisfy their deadlines throughout the measurements, demonstrating the practical feasibility of the generated ATS configurations.

%% file: Chap/7-summary.tex
\section{Conclusion}
\label{sec:conclusion}
This paper presents an ATS routing and scheduling framework integrating DDARS, HAPA-ATS, and end-to-end repair.
DDARS selects routes by considering route length, link utilization, and per-hop deadline distribution.
HAPA-ATS reassigns per-hop unschedulable flows to higher-priority queues while retaining schedulable flows at lower-priority levels.
The Repair procedure exploits end-to-end slack by moving selected interfering flows to lower-priority queues without making the adjusted flows unschedulable.
Experiments demonstrate that the framework improves schedulability and computational efficiency.
The underlying priority-assignment principles may also apply to other priority-based real-time networks.
Future work will investigate improved deadline decomposition, dynamic and mixed-criticality traffic, additional TSN mechanisms, and distributed scheduling for large-scale ATS networks.